\documentclass{article}
\usepackage[T1]{fontenc}
\usepackage[final]{colm2026_conference}

\usepackage{microtype}
\usepackage{hyperref}
\usepackage{url}
\usepackage{booktabs}
\usepackage{graphicx}
\usepackage{makecell}
\usepackage{array}
\usepackage{float}
\newcolumntype{L}[1]{>{\raggedright\arraybackslash}p{#1}}
\usepackage{xcolor}
\usepackage{amsmath}
\usepackage{lineno}

\definecolor{darkblue}{rgb}{0, 0, 0.5}
\hypersetup{colorlinks=true, citecolor=darkblue, linkcolor=darkblue, urlcolor=darkblue}

\newcommand{\pp}{\,pp}
\newcommand{\ci}[2]{[#1,\,#2]}

\title{What Do Code Judges Add Beyond Public Tests\\and Generator Priors?}

\author{Taleb Alhajji \& Yonghong He\\
Tsinghua University}

\begin{document}

\ifcolmsubmission
\linenumbers
\fi

\maketitle

\begin{abstract}
Code generation systems often write several programs for one problem, run them on public examples, and must return one. When several pass, the examples cannot separate them, yet some may fail on untried inputs, so the last choice matters. We ask what a language-model judge adds at this step, beyond the public tests and knowing which model wrote each program. We hold each candidate pool fixed, change only the chooser, and score every choice on hidden tests that no chooser sees. In a prospective study of 1,450 Codeforces and contest-jury problems, DeepSeek judging raises acceptance from about 74\% to 78\% on the 1,057 problems with a public passer; part of this gain depends on the time limit. The gain is small because most pools leave little choice. Where passing programs include both accepted and rejected ones, DeepSeek picks an accepted program 87--97\% of the time when it judges, against 56--67\% for uniform choice. In every collection where we ran this comparison, restricting the choice to public passers was not worse than judging the whole pool, and unfiltered choice lost up to 17.45 percentage points. On retrospective mixed-generator pools, preferring the generator with the best public pass rate, with no model calls, recovers 61--75\% of the judge gain, and judges keep a paired advantage over this rule of about 3--4 points. These results support filtering before judging, and reading each judge gain next to the pool's remaining room and, on mixed-generator pools, the generator rule.
\end{abstract}

\section{Introduction}

Many code generation systems sample several programs for the same problem, which raises the chance that one of them is correct \citep{monkeys}. They run the samples on the public examples in the problem statement and discard those that fail. The system must still return one program. When several survive, the examples cannot tell them apart, and a language-model judge can read the code and pick one.

\textbf{An illustrative example.} This small case is constructed for exposition and is not from our data. A problem asks for the largest sum of two neighboring numbers. Its public example is the input \texttt{1 5 2 3} with expected output \texttt{7}. Program A is correct. Program B starts its running best at 0, so it can never report a sum below 0. Both programs print 7 and pass the example. On the hidden input \texttt{-5 -2 -3} the answer is $-5$. Program A prints $-5$ and Program B prints 0. The public tests cannot separate these two programs, so a chooser must.

For a deployed system, the relevant comparison for a judge is the choice the public tests already support. Many judge evaluations measure agreement between judge scores and correctness labels, or best-of-$N$ accuracy without the public tests a deployed system would run first \citep{cjb,nofree,v01}; these quantities answer related but different questions. We study the decision that remains after filtering. \emph{After public tests have filtered the candidates, how much does a language-model judge improve the final choice, and how much of that improvement could a rule that uses only generator identity reproduce without model calls?} We also measure how much room the candidates leave, because a small gain means something different when a perfect chooser could barely have done better.

\begin{figure}[t]
\centering
\includegraphics[width=\linewidth]{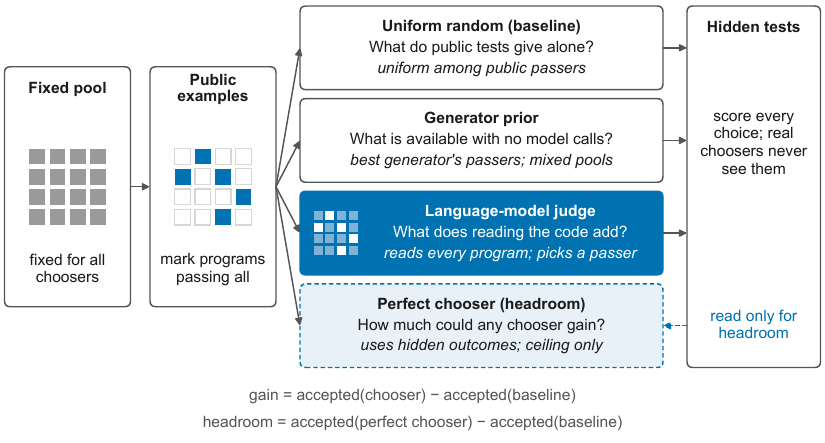}
\caption{The four choosers on one fixed pool. Candidate programs and their public-example results never change. The baseline chooses uniformly among programs that pass every public example. The generator prior uses no model calls and applies only to mixed-generator pools, because the prospective pools have one generator. The judge reads every program but must return a public passer whenever one exists; a missing or invalid judgment falls back to the baseline. The perfect chooser is a measuring device, not a usable method: it consults hidden outcomes to mark the headroom. Hidden tests score each choice and are never shown to the other three choosers.}
\label{fig:setup}
\end{figure}

We compare four choosers on the same fixed candidates, and each rung of this ladder answers one question (Figure~\ref{fig:setup}). \emph{Uniform random choice among public passers}, our baseline, shows what the public tests give alone. \emph{Preferring the strongest generator} shows what is available with no model calls. A \emph{language-model judge} shows what reading the code adds. A \emph{perfect chooser}, which always picks an accepted program when the pool holds one, marks the most any chooser could gain. We call that margin over the baseline the \emph{headroom}. Hidden tests, which no real chooser sees, decide whether each selected program is accepted.

Two experiments carry the main results, and they ask different questions. The \emph{prospective single-generator study} covers 1,450 Codeforces and contest-jury problems, the latter being official problem packages from regional, national and local programming contests with their full jury test suites. One model, Claude Haiku 4.5, wrote the 16 candidates for every problem, so a generator prior cannot apply, and the question is how much a judge improves on random choice among public passers. We fixed its decision rule, parser, execution limits and success criteria before generating its evaluation candidates. The \emph{retrospective mixed-generator study} covers 485 Codeforces and LiveCodeBench problems whose 16 candidates come from three generators, and it asks whether a judge improves on preferring the strongest generator. The two studies use different problems, so we report them separately and never pool them. Two further retrospective collections, Python functions and a near-ceiling LiveCodeBench pool, show how the results change with the room to improve.

Our findings:
\begin{enumerate}
\setlength{\itemsep}{1pt}
\item \textbf{Selection with and without public-test filtering.} In every collection where we ran the comparison, restricting the final choice to public passers was not worse than judging the whole pool, and unfiltered choice lost up to 17.45 percentage points (pp) to a random public passer.
\item \textbf{Judge gains after filtering.} In the prospective study, DeepSeek raises acceptance from about 74\% to about 78\% on the 1,057 problems with a public passer, a positive gain whose 95\% interval excludes zero; part of this gain depends on the time limit. Three other judge models (\texttt{gpt-6.1-sol}, called Sol below, Qwen3.8-Max and GLM-5.2) have gains of similar size on the same pools: every paired difference between judges lies within about 1\pp{} and every interval includes zero.
\item \textbf{Pool headroom and the share judges capture.} On 1,275 of 1,450 problems no chooser could improve on the baseline, so the pools rather than the judges limit the gain. Both predeclared gain criteria pass, but the joint test, which also required 10--30\pp{} of headroom, fails. Where a choice matters, judges usually pick an accepted program, and DeepSeek captures 71--88\% of the headroom on public-pass tasks.
\item \textbf{Comparison with a generator-identity rule.} On the retrospective mixed pools, a zero-call rule learned from public tests on disjoint tasks recovers 61--75\% of the judge gain. Judges keep a paired advantage over it of about 3--4\pp{}.
\item \textbf{Comparison with execution-based signals.} In the prospective pools, each of the four judges has a higher gain than having Sol write its own solution and rank candidates by agreement with it, and every paired interval lies above zero.
\end{enumerate}

We contribute a paired measurement design for judge gains after public filtering, with two reference quantities against which such gains can be read: the headroom of the pool and a generator-prior baseline. In our data, both change the interpretation of the judge gain: headroom shows how much of the available improvement a judge captures, and the prior shows how much of the gain generator identity alone reproduces.

\section{Related work}

\textbf{Verifiers and reward models for best-of-$N$.} Trained verifiers rerank sampled solutions to math problems \citep{cobbe2021verifiers}, process supervision scores individual steps \citep{lightman2024verify}, and generative verifiers cast verification as next-token prediction \citep{zhang2025genrm}. Self-consistency picks the most frequent final answer without a verifier \citep{wang2023selfconsistency}. RewardBench and Preference Proxy Evaluations measure reward models by preference accuracy and by best-of-$N$ selection on verifiable tasks \citep{lambert2025rewardbench,ppe}. These works mainly compare a verifier with random or majority choice. Our comparator is the choice that public tests already make, and we also report how much a perfect chooser could have added.

\textbf{LLM judges and their evaluation.} LLM-as-a-judge was validated by agreement with human preferences \citep{zheng2023judging}. CodeJudgeBench tests execution-grounded code judgments and best-of-$N$ selection \citep{cjb}; No Free Labels shows that judge accuracy depends on access to correct references \citep{nofree}; and \citet{v01} shows that good aggregate agreement can coexist with poor within-task decisions. Committing to an answer before inspecting candidates is a known control for reference-free judging \citep{zhou}. Our outcome is the paired change in accepted selections over a fixed public-test baseline.

\textbf{Execution-based reranking for code.} MBR-exec selects programs whose outputs agree with the most other samples \citep{shi2022mbrexec}; LEVER trains a verifier on execution results \citep{ni2023lever}; Coder-Reviewer reranking scores a program by combining the likelihood of the code given the problem with that of the problem given the code \citep{zhang2023coderreviewer}; CodeT and AlphaCode cluster programs by behaviour on generated tests \citep{codet,alphacode}; and S* constructs distinguishing inputs \citep{sstar}. Repository agents combine tests with model judgment as well \citep{r2egym,agentless,codemonkeys}. Our agreement, timing and solve-and-agree comparators are simple static versions of these signals. They contrast reading candidate code with supplying an independent execution signal; they are not complete adaptive testing procedures.

\section{Study design}
\label{sec:design}

\subsection{Setting and terms}
\label{sec:terms}

A \emph{task} is one programming problem. A \emph{candidate} is one generated program, and a \emph{pool} is the fixed set of candidates for a task. Each task has \emph{public} examples, shown in its statement, and \emph{hidden} tests used only for scoring. The \emph{public pass set} holds the candidates that pass every public example, and \emph{public-pass tasks} have a known nonempty pass set. Results ``over all tasks'' use the \emph{full frame}: every task in a collection, including tasks with an empty or unknown pass set.

Some candidate outcomes stay unresolved because of environment, memory or checker limits. We report an \emph{identification range} $a$--$b$ that covers every way of resolving them, and a bracketed paired 95\% interval $[l, u]$ from whole-task bootstrap resampling (lower endpoint's lower quantile, upper endpoint's upper quantile). An unresolved outcome receives the same label under both choosers before resampling. Intervals are pointwise, not simultaneous.

\subsection{The choosers}
\label{sec:choosers}

We describe the choosers in ladder order, from the public tests alone up to a perfect chooser.

\textbf{Baseline.} The \emph{baseline} chooses uniformly within the pass set. If the pass set is empty, it chooses uniformly among candidates passing the most public cases, and if public status is unknown, uniformly among delivered candidates.

\textbf{Generator prior.} The \emph{generator prior} ranks generators by their public pass rate on 461 disjoint calibration tasks and chooses uniformly among the public passers of the highest-ranked generator present. It makes no model calls and deliberately uses generator identity.

\textbf{Judges.} Pointwise judges score each candidate separately. Listwise judges rank the whole pool in two ballots with reversed display order and average the scores. The judges are \texttt{gpt-6.1-sol} (Sol, requested medium reasoning), \texttt{deepseek-v4-pro} (DeepSeek, requested low effort with thinking enabled in the prospective study), \texttt{qwen3.8-max} and \texttt{glm-5.2} (provider defaults); Athene-RM-70B \citep{athene} is a reward model whose scores come with the Python function pools \citep{ppe}. Judges see the public task and the candidate code, never generator identities or outcomes. The final choice is the top-ranked public passer, with uniform choice among ties. Singleton pass sets need no judgment, and a missing or invalid judgment falls back to the baseline.

\textbf{Perfect chooser.} The perfect chooser takes the best available candidate, using hidden outcomes that no real chooser has. \emph{Headroom} is its acceptance rate minus the baseline's, the most any chooser could add.

\textbf{Execution-based comparators.} \emph{Solve-and-agree} has the judge model write its own solution and test inputs without seeing the candidates, then ranks candidates by output agreement with that solution; the solution is an instrument, never a candidate or a reference. \emph{Output agreement} picks the largest group of candidates with identical outputs on model-written inputs, and \emph{timing} picks the candidate fastest on the public examples.

\subsection{The collections}
\label{sec:collections}

Table~\ref{tab:data} lists the four collections and the question each one answers. They differ mainly in how much room they leave. The Python functions are a standard benchmark. The Sol-generated LiveCodeBench pool shows what happens near the ceiling, where a random public passer is already accepted 97--98\% of the time. It was written by the model that judges it (\texttt{gpt-6.1-sol}, generated at requested low reasoning), so judging there is self-judging. The mixed Codeforces/LiveCodeBench pools combine three generators, which tests whether a judge does more than find the strongest one. The Codeforces/jury collection is the test planned in advance. Nested pool sizes and repeated ballots reuse tasks and are not independent replications.

\begin{table}[t]
\centering
\footnotesize
\setlength{\tabcolsep}{3pt}
\begin{tabular}{@{}L{2.35cm}L{3.75cm}L{1.6cm}L{2.2cm}L{3.0cm}@{}}
\toprule
Collection & Candidates & Tasks & Hidden check & Question it answers \\
\midrule
Python functions & MBPP-Plus pools from \citet{ppe}; one generator per task (Claude-3-Haiku, Llama-3-8B, GPT-4o-mini or Gemma-2-9B) & 256; pools of 16 and 32 & Withheld benchmark acceptance tests & Does a judge improve the choice on a standard benchmark? \\
Sol-generated LiveCodeBench & 16 programs from \texttt{gpt-6.1-sol} per LiveCodeBench task \citep{lcb} & 142 & Complete benchmark tests & What happens near the ceiling, with little room to improve? \\
Mixed Codeforces/ LiveCodeBench & 8 Qwen3-8B, 4 Claude Haiku 4.5 and 4 Qwen3.6-Plus programs per task & 485 (339 CF, 146 LCB) & Public examples plus hidden contest checks & Does the judge do more than find the strongest generator? \\
Codeforces/jury (prospective) & 16 Claude Haiku 4.5 programs per task; Open-R1 Codeforces \citep{penedo2025codeforces} and contest-jury packages & 1,450 (1,133 CF, 317 jury) & Public examples plus complete jury or benchmark suites & How much does a judge improve on random choice in a test planned in advance? \\
\bottomrule
\end{tabular}
\caption{The four collections and why each is included. Task counts are all audited tasks, not only those with a public passer. CF is Codeforces and LCB is LiveCodeBench. Public tests are part of acceptance, so a task with no public passer has no valid winner.}
\label{tab:data}
\end{table}

\subsection{Outcomes}
\label{sec:outcomes}

Hidden checks are independent of every chooser. A selected program is \emph{accepted} when it passes the stated tests within the execution limits, and we claim nothing beyond that. Codeforces uses a per-case wall deadline of three times the official limit, and LiveCodeBench keeps its six-second alarm. Candidate code is never repaired or replaced. Unless marked as over all tasks, gains are percentage-point changes over the baseline on public-pass tasks, with tied candidates given equal selection probability. No comprehensive label-noise audit was run on the prospective pools.

\subsection{Confirmatory and exploratory analyses}
\label{sec:status}

For the Codeforces/jury collection, the DeepSeek rule, parser, execution limits, sample size and success criteria were fixed before evaluation candidates were generated, and each task's choice was sealed before its hidden outcomes were joined. Success required a positive lower 95\% bound on the gain over all tasks and over tasks with known public status, and a headroom interval entirely inside 10--30\pp{}. These criteria together form the joint test, and Section~\ref{sec:headroom} reports its outcome. Generation used the only pilot generator whose candidate pass rate fell in a fixed 20--50\% window (Appendix~\ref{app:prospective}). This is the confirmatory study, preregistered in exactly this sense.

The other three collections are retrospective. The always-picking control, the six Python-function exclusions, the 3$\times$ deadline and the pass-set reranking analyses of those pools were set after earlier results on them had been seen. The Sol, Qwen3.8-Max and GLM-5.2 judges reuse the frozen prospective pools. Sol and GLM-5.2 failed the original pilot format check; at the authors' request after the pilot, the check was relaxed to at least 57 of 60 ballots valid under the existing tolerant parser, before any of their evaluation calls (Appendix~\ref{app:judges}).

\section{Results}

\subsection{Selection with and without public-test filtering}
\label{sec:filter}

Should a judge choose from the whole pool, or only from programs that pass the public examples? In every collection where we ran this comparison, restricting the final choice to public passers was not worse than judging the whole pool. On Python functions and Sol-generated LiveCodeBench, unfiltered judges have lower acceptance than the plain public-test choice. With 16 candidates on Python functions, Athene's full-pool choice is accepted 17.45\pp{} less often than a random public passer \ci{$-$23.15}{$-$11.67}. Sol listwise judging loses 10.31\pp{} \ci{$-$14.20}{$-$6.12} there at 32 candidates, and 3.51--4.48\pp{} \ci{$-$8.18}{$-$0.48} on Sol-generated LiveCodeBench. All unfiltered Sol results here use requested low reasoning, the only setting run for this control.

On mixed pools, unfiltered judging over all 485 tasks has a positive gain, about 5.5--6.9\pp{} (5.47--6.08 for Sol pointwise and 6.18--6.91 for DeepSeek). Reranking only the public passers, with the public-test choice as fallback, gains 1.3--1.5 times as much on the same tasks: 8.12--8.64 and 8.54--8.99\pp{}, or 142--149\% and 130--138\% of the unfiltered gain (Appendix~\ref{app:limits}). The unfiltered picks help explain the difference. On tasks with a public passer, the reward model's top full-pool pick fails a public example 20.63--22.83\% of the time, and language-model judges at the primary setting up to 10.31\% (Sol strict listwise on mixed pools). Every result below therefore restricts the final choice to public passers.

\subsection{Judge gains after filtering}
\label{sec:gain}

In the prospective study, DeepSeek raises acceptance on the 1,057 public-pass tasks from 73.20--74.41\% to 77.58--78.62\%, a gain of 4.14--4.45\pp{} \ci{3.27}{5.39} (Table~\ref{tab:panel}). Over all 1,450 tasks, the confirmatory analysis gives 3.05--3.47\pp{} \ci{2.38}{4.22}, and resampling 817 contest families instead of tasks gives \ci{2.36}{4.21}. The gain is positive on each source: 4.35--4.46\pp{} on 873 Codeforces tasks and 3.16--4.43\pp{} on 184 jury tasks. In a coupled single-winner sensitivity, DeepSeek wins 49 discordant tasks and loses 1 (exact McNemar $p = 9.1\times10^{-14}$). Part of this gain depends on the time limit (Section~\ref{sec:mechanism}).

\begin{table}[t]
\centering
\small
\setlength{\tabcolsep}{5pt}
\begin{tabular}{@{}lcccc@{}}
\toprule
Judge & \makecell{All tasks\\(1,450)} & \makecell{Public pass\\(1,057)} & \makecell{Codeforces pass\\(873)} & \makecell{Jury pass\\(184)} \\
\midrule
DeepSeek listwise & \makecell{3.05--3.47\\\ci{2.39}{4.22}} & \makecell{4.14--4.45\\\ci{3.27}{5.39}} & \makecell{4.35--4.46\\\ci{3.46}{5.45}} & \makecell{3.16--4.43\\\ci{0.61}{7.46}} \\
Sol listwise & \makecell{2.99--3.54\\\ci{2.31}{4.30}} & \makecell{4.01--4.37\\\ci{3.14}{5.30}} & \makecell{4.09--4.21\\\ci{3.18}{5.20}} & \makecell{3.65--5.10\\\ci{1.13}{8.12}} \\
Qwen3.8-Max listwise & \makecell{2.84--3.50\\\ci{2.16}{4.26}} & \makecell{3.80--4.31\\\ci{2.89}{5.24}} & \makecell{3.95--4.07\\\ci{3.06}{5.07}} & \makecell{3.07--5.48\\\ci{0.31}{8.55}} \\
GLM-5.2 listwise & \makecell{2.76--3.13\\\ci{2.14}{3.81}} & \makecell{3.67--3.97\\\ci{2.87}{4.84}} & \makecell{3.74--3.85\\\ci{2.90}{4.77}} & \makecell{3.33--4.55\\\ci{1.30}{7.07}} \\
Sol solve-and-agree & \makecell{1.88\\\ci{1.44}{2.36}} & \makecell{2.58\\\ci{1.95}{3.23}} & \makecell{2.63\\\ci{1.95}{3.36}} & \makecell{2.35\\\ci{0.94}{4.12}} \\
\bottomrule
\end{tabular}
\caption{Prospective Codeforces/jury pools: gain over the public-test baseline in pp, identification range with paired 95\% interval (10,000 whole-task draws, one specification for the whole table). Task counts in parentheses. All judges choose from the same frozen pools.}
\label{tab:panel}
\end{table}

The three other judge models have gains of similar size to DeepSeek's. Sol, Qwen3.8-Max and GLM-5.2 gain 2.76--3.54\pp{} over all tasks with positive lower bounds. Every paired difference between two listwise judges lies within about 1\pp{}, and every 95\% interval includes zero (all inside \ci{$-$0.73}{1.20} on the combined Codeforces and jury tasks; Appendix~\ref{app:judges}).

The judges differ mainly in availability. On the 949 tasks that every listwise judge was called on, DeepSeek fell back to the baseline on 16 (1.7\%), Sol on 21 (2.2\%), Qwen3.8-Max on 84 (8.9\%) and GLM-5.2 on 135 (14.2\%). Qwen3.8-Max and GLM-5.2 ran under a ceiling of two requests per ballot, against up to twelve for Sol, and provider no-answers cause 50 of Qwen3.8-Max's 84 fallbacks and 49 of GLM-5.2's 135; GLM-5.2's other 86 are invalid ballots. Restricting each judge to its own usable tasks leaves every difference from DeepSeek indistinguishable from zero, but GLM-5.2's identified order flips: it trails DeepSeek by 0.19--0.45\pp{} over all tasks and leads it by 0.28--0.61\pp{} on its own 814 usable tasks.

\subsection{Pool headroom and the share judges capture}
\label{sec:headroom}

\begin{figure}[t]
\centering
\includegraphics[width=\linewidth]{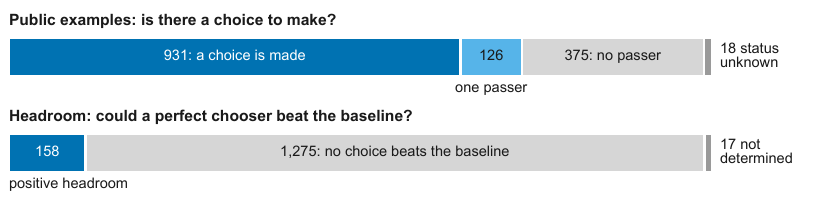}
\caption{Where a judge can matter in the prospective pools (1,450 tasks, 16 candidates each). Top: public-example status; 931 tasks have two or more public passers. Bottom: headroom; on 1,275 tasks no chooser can improve on the baseline, 158 have positive headroom, and 17 are not determined by the resolved outcomes.}
\label{fig:where}
\end{figure}

Why is the gain not larger? The prospective pools leave little to choose. Of 1,057 public-pass tasks, 126 have a single passer, so a choice is made on 931 (Figure~\ref{fig:where}). On 1,275 of all 1,450 tasks no chooser could improve on the baseline: every passer is accepted, every passer is rejected, or there is no passer. Over all 1,450 tasks a perfect chooser could add 3.83--4.78\pp{} \ci{3.14}{5.65} in the confirmatory analysis, against DeepSeek's 3.05--3.47\pp{} on the same tasks. That headroom is well below the predeclared 10--30\pp{} regime. Both gain criteria pass, and the joint test fails on the headroom criterion. The ceiling on the gain is therefore set by the pools. The generator pilot targeted candidate pass rates, not headroom after filtering, and nothing in the protocol guaranteed a pool with more to gain.

Where a choice matters, judges usually pick an accepted program. In pass sets that hold both an accepted and a rejected program, DeepSeek picks an accepted one 96.99\% of the time on 127 judged Codeforces tasks, against 66.55--67.11\% for uniform choice, and 87.06\% on 22 judged jury tasks, against 56.10--58.37\%. Counting every mixed set with fallback included, the other listwise judges reach 91.95--94.37\% on Codeforces and 82.98--89.23\% on jury tasks (Appendix~\ref{app:prospective}). This subset is defined with hidden labels, so it explains the gain and cannot serve as a routing rule. Measured against headroom, DeepSeek captures 71--88\% of what the public-pass tasks allow (84--90\% on Codeforces, 36--81\% on jury).

\begin{figure}[t]
\centering
\includegraphics[width=\linewidth]{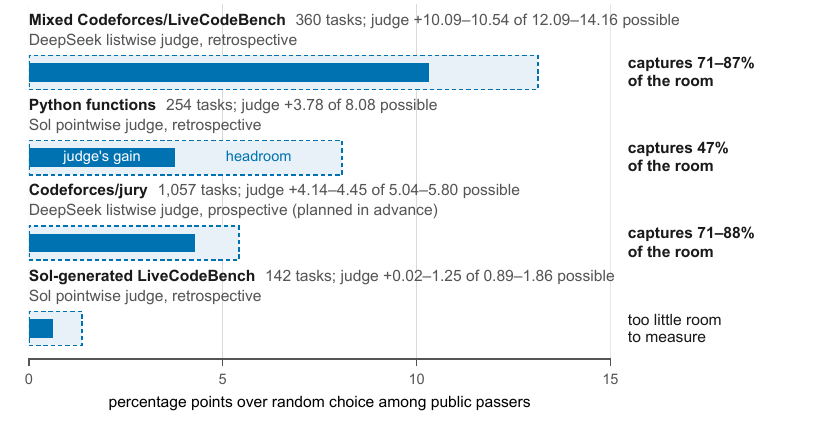}
\caption{Judges capture most of the room on the two contest collections and about half on Python functions, while the Sol-generated LiveCodeBench pool leaves too little room to measure. One row per collection, on public-pass tasks with 16 candidates. The light bar is the headroom (the room to improve), the most a perfect chooser could gain over random choice among public passers, and the dark bar inside it is the judge's gain. Each bar is drawn at the midpoint of its identification range; the printed values give the full ranges in pp, and 95\% intervals are in Tables~\ref{tab:panel} and~\ref{tab:retro}. The label on the right is the judge's share of the headroom. No share is given for Sol-generated LiveCodeBench because its headroom interval reaches 0.09\pp{}.}
\label{fig:headroom}
\end{figure}

The three retrospective collections show the same relation between gain and headroom (Figure~\ref{fig:headroom}, Table~\ref{tab:retro}). The gain is large where headroom is large: on mixed pools DeepSeek gains 10.09--10.54\pp{} against headroom of 12.09--14.16\pp{}. It is moderate on Python functions, 3.13 to 4.14\pp{} across the three choosers, against 8.08\pp{}. On the Sol-generated LiveCodeBench pool, a random public passer is already accepted 97.44--98.41\% of the time, headroom is 0.89--1.86\pp{}, and every judge interval includes zero. Judge gains have intervals above zero in three of the four collections; in the fourth, the near-ceiling pool, no gain is established and there is almost nothing to gain.

\begin{table}[t]
\centering
\small
\setlength{\tabcolsep}{4pt}
\begin{tabular}{@{}llrrrr@{}}
\toprule
Collection (tasks) & Chooser & \makecell[r]{Baseline\\\%} & \makecell[r]{Gain\\{}[95\%]} & \makecell[r]{Headroom\\{}[95\%]} & \makecell[r]{Captured\\\%} \\
\midrule
\makecell[l]{Python\\functions (254)} & Sol pointwise & 91.53 & \makecell[r]{3.78\\\ci{1.80}{5.77}} & \makecell[r]{8.08\\\ci{5.96}{10.35}} & 46.78 \\
 & Sol listwise & & \makecell[r]{3.13\\\ci{1.04}{5.26}} & & 38.77 \\
 & Athene-RM-70B & & \makecell[r]{4.14\\\ci{1.39}{6.85}} & & 51.27 \\
\addlinespace
\makecell[l]{Sol-generated\\LiveCodeBench (142)} & Sol pointwise & \makecell[r]{97.44--\\98.41} & \makecell[r]{0.02--1.25\\\ci{$-$0.82}{2.79}} & \makecell[r]{0.89--1.86\\\ci{0.09}{3.79}} & -- \\
 & Sol listwise & & \makecell[r]{0.28--0.81\\\ci{$-$0.20}{1.49}} & & -- \\
\addlinespace
\makecell[l]{Mixed Codeforces/\\LiveCodeBench (360)} & Sol pointwise & \makecell[r]{55.87--\\56.86} & \makecell[r]{10.89--11.52\\\ci{8.62}{13.96}} & \makecell[r]{12.09--14.16\\\ci{9.79}{16.87}} & \makecell[r]{76.94--\\95.28} \\
 & DeepSeek listwise & & \makecell[r]{10.09--10.54\\\ci{7.85}{12.95}} & & \makecell[r]{71.26--\\87.19} \\
\bottomrule
\end{tabular}
\caption{Retrospective collections, public-pass tasks, 16 candidates: gain and headroom over the public-test baseline in pp (20,000 whole-task draws). Captured is gain divided by headroom over the identification envelopes, not a confidence interval; it is omitted where the headroom interval reaches below 2\pp{}. Appendix~\ref{app:full} has all choosers, both fallback policies and 32-candidate pools.}
\label{tab:retro}
\end{table}

\subsection{Comparison with a generator-identity rule}
\label{sec:prior}

\begin{figure}[t]
\centering
\includegraphics[width=\linewidth]{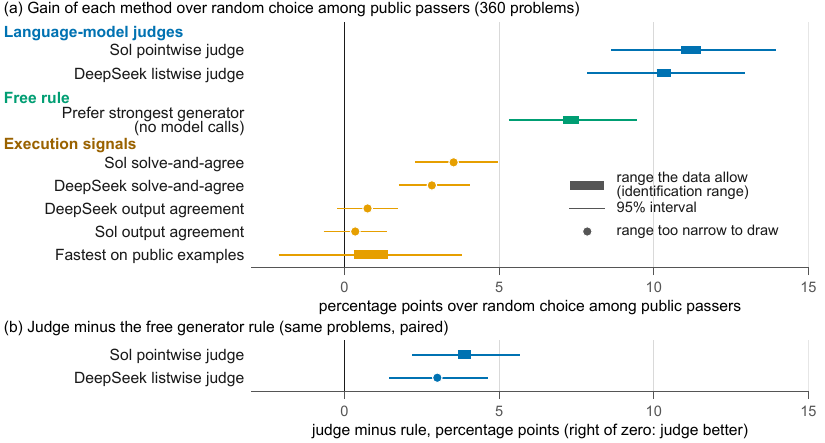}
\caption{Ways of choosing among the same programs on the 360 public-pass tasks of the mixed Codeforces and LiveCodeBench pools. The free rule of preferring the strongest generator (the generator prior) recovers 61--75\% of the judges' gain, the execution signals gain less, and in a paired comparison on the same tasks each judge's acceptance exceeds the rule's by about 3--4\pp{}. (a) Gain over the public-test baseline, with rows grouped as language-model judges, the free rule and execution signals. (b) Judge minus generator prior, paired task by task and drawn on the same scale as (a); read it directly rather than from the overlap of intervals in (a). Thick segments are identification ranges, thin lines are paired 95\% intervals, and dots mark ranges too narrow to draw.}
\label{fig:methods}
\end{figure}

When candidates come from several generators, the identity of the generator already carries information about correctness, so part of a judge's gain could come from finding the strongest generator. On the 360 public-pass tasks of the retrospective mixed pools, the generator prior gains 7.06--7.57\pp{} \ci{5.31}{9.46} with no model calls (Figure~\ref{fig:methods}a). It prefers Qwen3.6-Plus, the generator with the highest public pass rate on the calibration tasks (50.54\%, against 21.96\% for Haiku and 19.96\% for Qwen3-8B), and picks it on 340 of 360 tasks. Its gain is 61--69\% of Sol's and 67--75\% of DeepSeek's. On the LiveCodeBench part of the pool the share is higher, 67--77\% for Sol and 75--84\% for DeepSeek. In direct paired comparisons on the same tasks, both judges have higher acceptance than the prior: Sol pointwise by 3.69--4.10\pp{} \ci{2.19}{5.69} and DeepSeek listwise by 2.93--3.08\pp{} \ci{1.46}{4.63} (Figure~\ref{fig:methods}b). The judges therefore add information that this generator-identity rule does not capture, although most of their gain over the baseline is available without model calls. This establishes an advantage over this prior, not over every generator-aware rule.

\subsection{Comparison with execution-based signals and the failures judges avoid}
\label{sec:mechanism}

The execution signals we tested have smaller gains than the judges. On mixed pools, timing gains 0.32--1.39\pp{} \ci{$-$2.13}{3.80}, and output agreement 0.28--0.42\pp{} \ci{$-$0.68}{1.37} with Sol inputs and 0.71--0.78\pp{} \ci{$-$0.23}{1.72} with DeepSeek inputs; all three intervals include zero. Solve-and-agree gains 3.48--3.57\pp{} with Sol and 2.80--2.86\pp{} with DeepSeek, 30.2--32.8\% and 26.5--28.3\% of the respective judge gains. In the prospective pools, solve-and-agree has a positive gain of its own (Table~\ref{tab:panel}), and every listwise judge has a higher gain than it over all tasks, with paired differences between 0.88 and 1.66\pp{} and every interval above zero; Sol listwise leads it by 1.43--1.79\pp{} \ci{0.70}{2.60} on public-pass tasks. In these pools, reading the candidates gave a larger gain than writing an independent solution and checking agreement.

\begin{figure}[t]
\centering
\includegraphics[width=\linewidth]{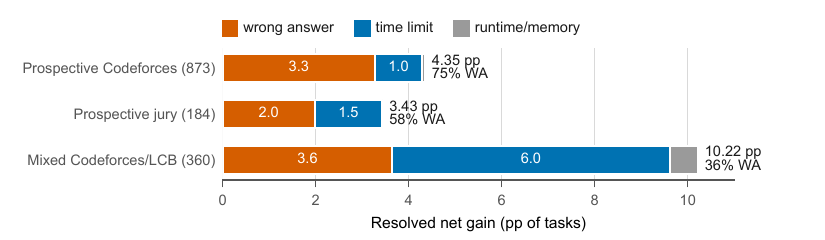}
\caption{Which failures DeepSeek's choice avoids. Each bar is the resolved net gain over the public-test baseline on public-pass tasks, split by the failure type of the program the judge avoided. WA is wrong answer and LCB is LiveCodeBench. Unresolved outcomes are excluded from the bars.}
\label{fig:failure}
\end{figure}

What the judge avoids depends on the pool (Figure~\ref{fig:failure}). We classify each outcome-changing pair of selected programs by the failing program's failure type, after cancelling shared selection probability. In the prospective study, wrong-answer avoidance supplies 32.20 of 44.26 resolved net task gains (72.8\%; 68.4--73.6\% counting unresolved outcomes), 75\% on Codeforces and 58\% on jury tasks. On mixed pools, avoiding programs that exceed the 3$\times$ deadline supplies 55.3--60.0\% of DeepSeek's net gain and 54.8--61.4\% of Sol's.

Part of the gain therefore depends on the time limit. Leaving every deadline-only failure unresolved, the prospective gain over all tasks becomes 0.36--4.91\pp{} \ci{$-$0.48}{5.77}. The wrong-answer component does not depend on the deadline, and it alone is 32.20 net tasks, about 2.2\pp{} of all 1,450 tasks.

\section{Discussion}

\textbf{Practical implications.} In settings like ours, the results support restricting the final choice to public passers when any exist, with the public-test choice as fallback. On mixed-generator pools, a public-test-calibrated generator prior is free to compute and recovered 61--75\% of the gain on the retrospective mixed pools, which makes it a natural comparator for a judge. Reporting headroom next to gain separates ``the judge chose badly'' from ``there was nothing to choose''.

\textbf{Sources of headroom.} Larger gains would require pools with more mixed pass sets; a generator pilot could target headroom after filtering rather than candidate pass rate. Our cross-collection comparison shows that gain tracks headroom; it does not identify whether difficulty or generator diversity causes the headroom.

\textbf{Rival explanations.} Exposure to older problems could inflate the Codeforces gain. Only 23 evaluation tasks, all jury, postdate every conservative cutoff of the pilot generators and DeepSeek. Their gain is 0.58--2.75\pp{} \ci{0.00}{7.68}, too few tasks for any conclusion.

\textbf{What selection does not settle.} We study choosing among existing candidates. We do not measure direct-solving accuracy, gains at matched compute, or whether the chosen program should be released at all. Question answering has no public tests and needs a different control; Appendix~\ref{app:qa} reports it.

\section{Limitations}

Results hold for the supplied checks under fixed execution limits; an accepted program passed these tests and may still be wrong on other inputs. Open-R1 uses its benchmark normaliser rather than the original Codeforces checker, and accepted reference programs show that the jury suites are usable, not that they recognise every correct program. No comprehensive label-noise audit was run on the prospective pools. The prospective study failed its predeclared 10--30\pp{} headroom criterion and therefore its joint test, because the pools set a lower ceiling. Part of the gain depends on the 3$\times$ deadline: with deadline-only failures left unresolved, the prospective gain over all tasks is 0.36--4.91\pp{} \ci{$-$0.48}{5.77}, the wrong-answer component alone is about 2.2\pp{}, and under generous limits the all-task intervals include zero. The three other collections are retrospective, analysed after earlier results on them were seen. The Sol-generated LiveCodeBench pool is judged by its own generator, and it shows no established gain for self-judging to explain. The additional judges reuse the prospective pools and have different output caps and request ceilings. Sol and GLM-5.2 were admitted after the format check was relaxed, and returned identifiers do not verify the served checkpoint or reasoning setting. The judges' advantage over the generator prior is an advantage over this prior, not over every generator-aware rule. Most solve-and-agree inputs have no verified legality. Nested pool sizes, ballots and candidates are not independent tasks, and intervals are pointwise, not simultaneous.

\section{Conclusion}

We measured what a language-model judge adds when a code generation system must return one program from a fixed pool after public tests have filtered it. Holding each pool fixed and scoring every choice on hidden tests, we compared random choice among public passers, a zero-call generator prior, four judge models and a perfect chooser, in one prospective study and three retrospective collections.

Our main findings are these. Restricting the choice to public passers was not worse than judging the whole pool in any collection where we compared them. After filtering, DeepSeek raised acceptance from about 74\% to about 78\% on the prospective public-pass tasks, the three other judge models had gains within about 1\pp{} of DeepSeek's, and part of that gain depends on the time limit. Most prospective tasks left no room for any chooser and the predeclared headroom criterion failed; where a choice mattered, the judges usually picked an accepted program. On retrospective mixed-generator pools, the generator prior recovered 61--75\% of the judge gain, and the judges kept a paired advantage over it. In the prospective pools, every judge also had a higher gain than having Sol write its own solution and rank candidates by agreement with it.

We read the small prospective gain as a statement about the candidate pools more than about the judges, since DeepSeek captured most of the little headroom the pools offered on the public-pass tasks. In our view, the generator result changes how judge gains on mixed pools should be read: much of what looks like the benefit of reading code is available from knowing which model wrote it. We think a judge gain is easier to interpret when it is reported with the pool's headroom and, on mixed pools, with a generator baseline.

Three questions remain open. First, do judges capture a similar share of the headroom on pools that leave more room after filtering, and does that room come from problem difficulty or from generator diversity? Second, does a judge gain remain under generous time limits, where our all-task intervals include zero? Third, how does choosing with a judge compare with direct solving at matched compute?

\section*{Reproducibility statement}

Section~\ref{sec:design} and Appendices~\ref{app:estimators}--\ref{app:judges} give the decision rules, fallback policy, execution limits, estimators and bootstrap specifications, and Appendix~\ref{app:judges} lists every judge's model identifier, requested effort, output cap and request ceiling. All analyses in this paper are computed from stored choices and labels; none requires new model calls. Upon publication we will release the generated candidate code and pool manifests for the Sol-generated LiveCodeBench, mixed Codeforces/LiveCodeBench and Codeforces/jury collections, with public-test results, sealed judge choices, outcome labels, and the analysis and plotting scripts. Third-party material, including the Python function pools and contest-jury packages, will be redistributed only where its terms permit; otherwise we will provide source identifiers and reconstruction instructions. A protocol document, provided as an ancillary file with this preprint, reproduces the frozen protocol of the prospective study, with freeze times relative to the first evaluation calls and the outcome join, every deviation including the relaxed format check, and SHA-256 hashes of the original files.

\bibliography{references}
\bibliographystyle{colm2026_conference}

\newpage
\appendix


\section{Estimators and uncertainty}
\label{app:estimators}

\textbf{Row labels.} Appendix tables use short row labels. Functions/16 and Functions/32 are the Python functions with 16 or 32 candidates per task; Sol-LCB/16 (or Sol-LCB) is the Sol-generated LiveCodeBench pool; Mixed/16 (or Mixed) is the mixed Codeforces/LiveCodeBench pool; and Prospective/16 (or Prospective) is the prospective Codeforces/jury collection. The number after the slash is the number of candidates per task.

For task $i$, let $a_{ik}$ and $c_{ik}$ be the probabilities that the judge and the comparator select candidate $k$, and $y_{ik}\in\{0,1\}$ its hidden acceptance label. The paired task gain is $g_i=\sum_k (a_{ik}-c_{ik})\,y_{ik}$, and a reported gain is the mean of $g_i$ over tasks, in percentage points. Ties give equal selection probability to every tied candidate. When some $y_{ik}$ are unresolved, we compute the sharp minimum and maximum of the mean gain with each unresolved label set once and shared by both choosers; this is the identification range. Headroom replaces $a_{ik}$ with the choice of the best available valid candidate. A judge-minus-prior contrast substitutes the prior's probabilities for $c_{ik}$ before taking bounds; it never subtracts two separately computed intervals.

Bracketed intervals resample whole tasks. The interval is the lower quantile of the lower-endpoint bootstrap distribution and the upper quantile of the upper-endpoint distribution, and it is pointwise, not simultaneous. Retrospective comparisons use 20,000 draws with seed 20261020. The confirmatory analysis uses 20,000 draws with seed 36035 (its contest-family sensitivity uses 10,000 family draws with seed 36036), and the five-judge panel on the same pools uses 10,000 common draws with seed 20261020; each table states which applies. The cached generous-limit sensitivities use 2,000 draws. Nested pool sizes, ballots and candidates never add independent tasks.

Gross wins and losses first cancel $\min(a_{ik},c_{ik})$ for every candidate. If $s$ is the remaining mass, residual judge candidate $k$ and comparator candidate $j$ receive joint mass $(a_{ik}-\min(a_{ik},c_{ik}))(c_{ij}-\min(c_{ij},a_{ij}))/s$. A pair with opposite known outcomes is a gross win or loss, and the failure-type decomposition (Appendix~\ref{app:mechanism}) classifies the failing member of each such pair. Identical policies produce no gross changes.

Pointwise reranking needs a score for every candidate in the pass set, and listwise reranking needs both ballots; otherwise the task falls back to the baseline. Columns marked ``no fallback'' instead give a missing judgment zero yield, which separates ranking quality from delivery.

\section{Full selection results after public filtering}
\label{app:full}

Table~\ref{tab:app-full} lists every chooser on the retrospective collections at the primary (requested medium) Sol setting. Gains are over the public-test baseline on public-pass tasks. \emph{Sol own tests} has Sol write up to eight input--output tests, runs every candidate on them, and makes one final judgment from the code and the test results. A delivery check that shows the pointwise judge only two candidates cannot rank the rest of the pool; with fallback it gains 0.00, and without fallback it loses 90.74 (16 candidates), 91.83 (32) and 96.73--97.70 (Sol-generated LiveCodeBench). The mixed-pool own-tests chooser was run at requested low reasoning only. The strict and tolerant Sol listwise rows on mixed pools use the same responses; the tolerant parser relaxes ranking-group consistency while keeping scores, decisions and candidate identities, and is a diagnostic, not a replacement parser. The prospective pools appear in Table~\ref{tab:panel} and Appendix~\ref{app:prospective}.

\begin{table}[h]
\centering
\small
\setlength{\tabcolsep}{3.2pt}
\begin{tabular}{@{}lrrrrr@{}}
\toprule
Chooser & \makecell[r]{No\\fallback} & \makecell[r]{With\\fallback} & 95\% interval & \makecell[r]{Wins /\\losses} & \makecell[r]{Calls/\\task} \\
\midrule
\multicolumn{6}{@{}l}{\emph{Python functions, 16 candidates, 254 public-pass tasks}}\\
Sol pointwise & 0.58 & 3.78 & [1.80, 5.77] & 13.2 / 3.6 & 9.98 \\
Sol listwise & $-$7.66 & 3.13 & [1.04, 5.26] & 11.6 / 3.7 & 1.98 \\
Sol own tests & $-$2.47 & 4.26 & [2.22, 6.39] & 13.6 / 2.8 & 1.98 \\
Athene-RM-70B & 4.14 & 4.14 & [1.39, 6.85] & 17.2 / 6.7 & 0.00 \\
\addlinespace
\multicolumn{6}{@{}l}{\emph{Python functions, 32 candidates, 252 tasks}}\\
Sol pointwise & $-$0.01 & 3.24 & [0.98, 5.41] & 13.3 / 5.2 & 19.89 \\
Sol listwise & 0.02 & 3.66 & [1.42, 5.93] & 13.3 / 4.1 & 2.00 \\
Sol own tests & 1.38 & 2.78 & [0.49, 5.07] & 12.1 / 5.0 & 2.00 \\
Athene-RM-70B & 2.61 & 2.61 & [$-$0.26, 5.49] & 15.6 / 9.0 & 0.00 \\
\addlinespace
\multicolumn{6}{@{}l}{\emph{Sol-generated LiveCodeBench, 16 candidates, 142 tasks}}\\
Sol pointwise & $-$4.21 to $-$2.98 & 0.02--1.25 & [$-$0.82, 2.79] & 0.6--1.9 / 0.1--0.5 & 15.71 \\
Sol listwise & $-$7.47 to $-$6.89 & 0.28--0.81 & [$-$0.20, 1.49] & 0.6--1.2 / 0.0--0.2 & 1.99 \\
Sol own tests & $-$1.19 to $-$0.73 & 0.22--0.68 & [$-$0.37, 1.34] & 0.6--1.0 / 0.0--0.3 & 1.99 \\
\addlinespace
\multicolumn{6}{@{}l}{\emph{Mixed Codeforces/LiveCodeBench, 16 candidates, 360 tasks}}\\
Sol pointwise & 10.89--11.52 & 10.89--11.52 & [8.62, 13.96] & 40.9--42.1 / 0.6--1.7 & 6.72 \\
Sol listwise, strict & $-$3.82 to $-$2.91 & 6.75--7.29 & [4.85, 9.40] & 26.1--27.3 / 1.0--1.8 & 1.77 \\
Sol listwise, tolerant & 10.62--11.53 & 10.76--11.67 & [8.43, 14.17] & 41.1--43.3 / 1.2--2.3 & 1.77 \\
DeepSeek listwise & 8.01--8.58 & 10.09--10.54 & [7.85, 12.95] & 38.2--39.4 / 1.5--1.9 & 1.77 \\
Sol solve-and-agree & $-$3.16 to $-$2.91 & 3.48--3.57 & [2.29, 4.96] & 12.6--12.9 / 0.0--0.1 & 0.89 \\
DeepSeek solve-and-agree & $-$2.99 to $-$2.85 & 2.80--2.86 & [1.76, 4.05] & 10.2--10.4 / 0.1 & 0.89 \\
Own tests (low only) & $-$24.56 to $-$24.08 & 1.11--1.13 & [0.35, 1.92] & 4.7--4.8 / 0.8 & 0.89 \\
\bottomrule
\end{tabular}
\caption{All choosers on the retrospective collections, public-pass tasks, gains in pp over the public-test baseline (20,000 draws). Wins and losses are expected gross task counts. Rows at 16 and 32 candidates reuse the same tasks.}
\label{tab:app-full}
\end{table}

Without fallback, several gains are null or negative: a judge that fails to deliver loses to a baseline that always delivers. Fallback changes availability, not ranking, so we report gains with fallback as primary. On the strict parser, Sol listwise produced a usable mixed-pool pick on 264 of 360 tasks, against 359 under the tolerant diagnostic.

\section{Generator prior and cheap comparators}
\label{app:prior}

The prior ranks generators by public pass rate on 461 calibration tasks disjoint from evaluation (Table~\ref{tab:app-rank}). A pass rate divides observed all-pass programs by requested slots; missing programs never count as passes, and unknown statuses are bounded separately. Ranking on the evaluation tasks' own public results gives the same order and identical choices. No hidden outcome enters either ranking. The prior picks Qwen3.6-Plus on 340 of 360 public-pass tasks, Haiku on 7 and Qwen3-8B on 13.

\begin{table}[h]
\centering
\small
\setlength{\tabcolsep}{4pt}
\begin{tabular}{@{}llrrrrr@{}}
\toprule
Split & Generator & Passes & Slots & Unknown & Pass \% & Bounds \% \\
\midrule
Calibration (461) & Qwen3.6-Plus & 932 & 1,844 & 19 & 50.54 & 50.54--51.57 \\
 & Haiku 4.5 & 405 & 1,844 & 5 & 21.96 & 21.96--22.23 \\
 & Qwen3-8B & 736 & 3,688 & 111 & 19.96 & 19.96--22.97 \\
Evaluation (485) & Qwen3.6-Plus & 1,118 & 1,940 & 6 & 57.63 & 57.63--57.94 \\
 & Haiku 4.5 & 510 & 1,940 & 7 & 26.29 & 26.29--26.65 \\
 & Qwen3-8B & 923 & 3,880 & 38 & 23.79 & 23.79--24.77 \\
\bottomrule
\end{tabular}
\caption{Public pass rates used to rank generators on the mixed pools.}
\label{tab:app-rank}
\end{table}

Table~\ref{tab:app-cheap} gives every comparator on the 360 mixed public-pass tasks, with the share of picks each method gives to each generator; Table~\ref{tab:app-source} splits the main methods by source. The prior recovers 61.3--69.5\% of the Sol pointwise gain and 66.9--75.0\% of the DeepSeek listwise gain. By source, it recovers 58.2--65.4\% (Sol) and 62.7--70.2\% (DeepSeek) on Codeforces, and 67.0--77.4\% (Sol) and 75.2--84.4\% (DeepSeek) on LiveCodeBench. Solve-and-agree recovers 30.2--32.8\% of Sol's gain and 26.5--28.3\% of DeepSeek's. All ratios are conservative identification envelopes, not confidence intervals. Output agreement does not follow candidate counts: Qwen3-8B supplies half the candidates but receives about a quarter of agreement picks.

\begin{table}[h]
\centering
\small
\setlength{\tabcolsep}{4pt}
\begin{tabular}{@{}llrr@{}}
\toprule
Method & Gain [95\%] & Calls/task & Q8 / H / Q+ picks \% \\
\midrule
Sol pointwise & 10.89--11.52 [8.62, 13.96] & 6.717 & 16.4 / 13.0 / 70.6 \\
DeepSeek listwise & 10.09--10.54 [7.85, 12.95] & 1.772 & 16.4 / 11.8 / 71.8 \\
Generator prior & 7.06--7.57 [5.31, 9.46] & 0 & 3.6 / 1.9 / 94.4 \\
Sol solve-and-agree & 3.48--3.57 [2.29, 4.96] & 0.886 & 21.7 / 15.1 / 63.2 \\
DeepSeek solve-and-agree & 2.80--2.86 [1.76, 4.05] & 0.886 & 22.5 / 15.5 / 62.0 \\
DeepSeek output agreement & 0.71--0.78 [$-$0.23, 1.72] & 0.886 & 25.7 / 15.8 / 58.4 \\
Sol output agreement & 0.28--0.42 [$-$0.68, 1.37] & 0.886 & 26.0 / 15.7 / 58.3 \\
Fastest on public examples & 0.32--1.39 [$-$2.13, 3.80] & 0 & 18.6 / 19.7 / 61.7 \\
\bottomrule
\end{tabular}
\caption{Comparators on the 360 mixed public-pass tasks (pp over the public-test baseline). Pick shares are Qwen3-8B / Claude Haiku 4.5 / Qwen3.6-Plus. Gross wins and losses are in Table~\ref{tab:app-full}. Agreement and solve-and-agree share one input-authoring call. Local execution and reward-model inference are not counted as calls.}
\label{tab:app-cheap}
\end{table}

\begin{table}[h]
\centering
\small
\begin{tabular}{@{}lll@{}}
\toprule
Method & Codeforces (243 tasks) & LiveCodeBench (117 tasks) \\
\midrule
Generator prior & 6.46--6.92 [4.47, 9.07] & 8.30--8.93 [4.93, 12.69] \\
Sol pointwise & 10.58--11.11 [7.90, 14.01] & 11.54--12.38 [7.34, 16.88] \\
DeepSeek listwise & 9.85--10.31 [7.27, 13.10] & 10.58--11.03 [6.36, 15.55] \\
Sol solve-and-agree & 2.98--3.07 [1.68, 4.59] & 4.54--4.63 [2.12, 7.50] \\
Fastest on public examples & 1.67--2.31 [$-$1.39, 5.26] & $-$2.49 to $-$0.52 [$-$6.63, 3.53] \\
\bottomrule
\end{tabular}
\caption{Mixed-pool gains by source (pp over the within-source public-test baseline).}
\label{tab:app-source}
\end{table}

On the other collections, choosing the fastest public passer gains 0.21 [$-$2.43, 2.74] (Python functions, 16 candidates), $-$0.96 [$-$3.81, 1.76] (32 candidates), $-$1.84 to 0.36 [$-$4.17, 2.07] (Sol-generated LiveCodeBench) and $-$0.76 to 0.37 [$-$1.76, 1.34] (prospective pools, public-pass tasks). Timing gives no established gain anywhere.

\section{Failure-type decomposition}
\label{app:mechanism}

Table~\ref{tab:app-mech} gives the net expected task counts by the failure type of the avoided program: wins avoiding a failure type minus losses introducing it. Unresolved mass is kept separate, and the time-limit share envelope includes it. On Python functions, runtime-error avoidance is nearly as large as wrong-answer avoidance for Sol. On Sol-generated LiveCodeBench nearly all resolved net gain is wrong-answer avoidance, but the net gain is under one task.

\begin{table}[h]
\centering
\small
\setlength{\tabcolsep}{3pt}
\begin{tabular}{@{}lrrrrrrr@{}}
\toprule
Collection: chooser & WA & Time & Runtime & Memory & Other & \makecell[r]{Unre-\\solved} & \makecell[r]{Time\\share \%} \\
\midrule
Functions/16: Sol pointwise & 4.59 & 0.44 & 4.40 & 0.00 & 0.17 & 0.00 & 4.6 \\
Functions/16: Sol listwise & 4.00 & 1.03 & 3.53 & 0.00 & $-$0.60 & 0.00 & 13.0 \\
Functions/16: Athene & 7.71 & 1.44 & 0.94 & 0.00 & 0.44 & 0.00 & 13.7 \\
Sol-LCB: Sol pointwise & 0.46 & 0.00 & $-$0.00 & 0.00 & 0.00 & 1.31 & 0.0 \\
Sol-LCB: Sol listwise & 0.58 & 0.00 & 0.00 & 0.00 & 0.00 & 0.57 & 0.0 \\
Mixed: Sol pointwise & 14.25 & 23.74 & 0.58 & 1.73 & 0.00 & 2.27 & 54.8--61.4 \\
Mixed: DeepSeek listwise & 13.12 & 21.47 & 0.46 & 1.73 & 0.00 & 1.65 & 55.3--60.0 \\
Prospective: DeepSeek, all & 32.20 & 11.54 & 0.52 & 0.00 & 0.00 & 2.82 & 24.5--27.1 \\
\quad Codeforces (873) & 28.56 & 8.86 & 0.52 & 0.00 & 0.00 & 0.99 & 23.4 \\
\quad Jury (184) & 3.63 & 2.68 & 0.00 & 0.00 & 0.00 & 1.83 & 42.4 \\
\bottomrule
\end{tabular}
\caption{Net expected task gains by failure type of the avoided program, public-pass tasks. WA is wrong answer. Time share is the time-limit share of resolved net gain, or its envelope when unresolved mass exists. In the prospective pools, DeepSeek's 45.67 gross wins against 1.42 gross losses (all time-limit) give 44.26 resolved net tasks; only DeepSeek was decomposed there.}
\label{tab:app-mech}
\end{table}

\section{Headroom}
\label{app:headroom}

Headroom is the acceptance obtainable by choosing a valid candidate whenever one exists, minus the baseline. Two full-frame figures exist for the mixed pools. Bounding unknown public statuses gives 10.46--12.65\pp{} over 485 tasks; assigning zero headroom to the 25 unknown-status tasks gives 8.98--10.51\pp{}. The main text uses the pass-set figure, 12.09--14.16\pp{}, which needs neither convention.

Table~\ref{tab:app-gen} compares single-generator subpools with random mixed subsets of the same size drawn from the same tasks (2,000 draws per task, averaged before resampling). Haiku-only and Qwen3-8B-only subpools leave less headroom than mixed subsets of the same size; Qwen3.6-Plus does not. This describes pool composition and does not explain the headroom of the prospective pools causally. Table~\ref{tab:app-rec} lists recovered shares wherever the headroom interval's lower end is at least 2\pp{}.

\begin{table}[h]
\centering
\small
\begin{tabular}{@{}lrrrr@{}}
\toprule
Subpool & Size & \makecell[r]{Nonempty\\pass set \%} & \makecell[r]{Headroom,\\full frame} & \makecell[r]{Headroom,\\pass set} \\
\midrule
Claude Haiku 4.5 only & 4 & 37.5 & 0.29--0.60 & 0.78--1.60 \\
Random mixed subset & 4 & 55.9 & 3.30--3.63 & 5.90--6.49 \\
Qwen3-8B only & 8 & 40.6 & 2.16--2.90 & 5.31--7.14 \\
Random mixed subset & 8 & 66.9 & 6.18--6.99 & 9.23--10.44 \\
Qwen3.6-Plus only & 4 & 70.1 & 3.40--4.18 & 4.85--5.96 \\
Random mixed subset & 4 & 55.9 & 3.29--3.62 & 5.89--6.48 \\
Full mixed pool & 16 & 74.2 & 8.98--10.51 & 12.09--14.16 \\
\bottomrule
\end{tabular}
\caption{Headroom (pp) by generator subpool on the 485 mixed tasks. Full-frame values assign zero headroom to tasks with no or unknown pass set.}
\label{tab:app-gen}
\end{table}

\begin{table}[h]
\centering
\small
\begin{tabular}{@{}llrrr@{}}
\toprule
Collection & Chooser & Headroom & Headroom 95\% & Captured \% \\
\midrule
Functions/16 & Sol pointwise & 8.08 & [5.96, 10.35] & 46.78 \\
 & Sol listwise & & & 38.77 \\
 & Sol own tests & & & 52.68 \\
 & Athene-RM-70B & & & 51.27 \\
Functions/32 & Sol pointwise & 8.17 & [6.04, 10.50] & 39.63 \\
 & Sol listwise & & & 44.80 \\
 & Sol own tests & & & 34.09 \\
 & Athene-RM-70B & & & 31.97 \\
Mixed/16 & Sol pointwise & 12.09--14.16 & [9.79, 16.87] & 76.94--95.28 \\
 & Sol listwise, strict & & & 47.68--60.30 \\
 & Sol listwise, tolerant & & & 76.02--96.50 \\
 & DeepSeek listwise & & & 71.26--87.19 \\
\bottomrule
\end{tabular}
\caption{Recovered share of headroom on public-pass tasks (retrospective collections, 20,000 draws). The share is a gain-over-headroom envelope, not a confidence interval. Values for the prospective study are in Appendix~\ref{app:prospective}.}
\label{tab:app-rec}
\end{table}

\section{Prospective Codeforces/jury study}
\label{app:prospective}

\textbf{Frame and timeline.} After source screens, the frame held 1,480 tasks: 1,450 for evaluation (1,133 Open-R1 Codeforces, 317 contest jury) and 30 disjoint pilot tasks. Open-R1 Codeforces uses the benchmark's normalising comparator on source-screened unique-output tasks. Jury tasks come from supplied ICPC-format regional, national and local packages. Every admitted suite was checked against unchanged, independently accepted reference programs before generation. The frame, the generator choice, the code-fence handling and the parser were all frozen before evaluation generation. Each task's choice was sealed before that task's hidden outcomes were executed, and the aggregate assembler read no labels. After evaluation began and before any inspection, a descriptive look at the first 100 tasks was written into the record; it changed no gate and allowed no early stopping (gain 1.72--1.79 [0.30, 3.66], headroom 2.53--2.60\pp{}).

\textbf{Generator pilot.} The rule chose the cheapest generator whose task-averaged candidate pass rate fell wholly inside 20--50\%, without consulting any judge (Table~\ref{tab:app-pilot}). Only Claude Haiku 4.5 qualified, although it was the most expensive route. The rule targets candidate pass rate, not headroom after filtering.

\begin{table}[h]
\centering
\small
\begin{tabular}{@{}lrrc@{}}
\toprule
Generator & Delivered / 480 & Candidate pass rate \% & Inside 20--50\% \\
\midrule
Qwen3-8B & 476 & 17.08--17.29 & no \\
Qwen3.6-Plus & 479 & 57.71--59.38 & no \\
Claude Haiku 4.5 & 477 & 29.38 & yes \\
\bottomrule
\end{tabular}
\caption{Generator pilot on 30 disjoint tasks, 16 candidates each.}
\label{tab:app-pilot}
\end{table}

\textbf{Power and criteria.} The planning value was the worst-case paired discordance in an earlier mixed-pool study, 46 of 485 tasks, whose 97.5\% Clopper--Pearson upper bound is 0.12448. Exact McNemar planning for a 3\pp{} gain at 80\% power needs 1,135 tasks; a 25\% allowance for clustering gives 1,450 (power 0.890). This calculation covers the gain criteria, not the headroom criterion. Table~\ref{tab:app-criteria} gives the outcomes.

\begin{table}[h]
\centering
\small
\begin{tabular}{@{}llll@{}}
\toprule
Criterion & Rule & Estimate [95\%] & Outcome \\
\midrule
Full-frame gain (1,450) & lower bound $>0$ & 3.05--3.47 [2.38, 4.22] & pass \\
Known-status gain (1,432) & lower bound $>0$ & 3.06--3.29 [2.41, 4.00] & pass \\
Full-frame headroom & interval inside 10--30\pp{} & 3.83--4.78 [3.14, 5.65] & fail \\
Joint test & all three & & fail \\
\bottomrule
\end{tabular}
\caption{Predeclared criteria (confirmatory analysis: 20,000 draws). Known-status tasks are the 1,057 with a public passer plus the 375 with none.}
\label{tab:app-criteria}
\end{table}

\textbf{Strata and yields.} The 1,450 tasks split into 1,057 with a public passer (873 Codeforces, 184 jury), 375 with none (245, 130) and 18 with unknown public status (15, 3). Of the 1,057, 126 have a single passer and skip judging. On public-pass tasks, baseline yields are 79.01--79.47\% on Codeforces and 45.63--50.39\% on jury. Headroom on public-pass tasks is 5.04--5.80 [4.11, 6.86] overall, 4.95--5.17 [3.99, 6.23] on Codeforces and 5.45--8.79 [3.00, 12.30] on jury. DeepSeek's recovered share is 71.42--88.34\% on public-pass tasks, 84.1--90.0\% on Codeforces and 35.9--81.2\% on jury, and 63.9--90.6\% over the full frame. Of the 1,450 tasks, 1,275 have zero headroom (891 public-pass, 375 with no passer, 9 unknown), 158 positive headroom (155 public-pass, 3 unknown) and 17 undetermined. One task's lower headroom bound is $1.1\times10^{-16}$ from floating-point error and is counted as zero.

\textbf{Sensitivities.} Resampling 817 contest families instead of tasks gives a full-frame interval of [2.36, 4.21] (jury, 37 families: [0.33, 4.32]). The coupled single-winner sensitivity has 49 wins and 1 loss on 1,443 resolved pairs (exact McNemar $p=9.1\times10^{-14}$). Judging only where no pass set exists would gain 0.04--0.23 [$-$0.17, 0.47]. Judging singleton pass sets too is not identified ($-$3.50 to 0.29). Leaving all deadline-only failures unresolved gives 0.36--4.91 [$-$0.48, 5.77] over the full frame and 1.28--6.32 [0.33, 7.43] on public-pass tasks; outer bounds that also let the public chooser change (30 tasks) give $-$1.11 to 6.79 [$-$2.16, 7.89]. These are re-scorings of stored outcomes, not a replay at a longer limit.

\textbf{Mixed pass sets.} Table~\ref{tab:app-mixedsets} shows how often each judge picks an accepted program when the pass set holds both a known accepted and a known rejected program. These sets are defined with hidden labels, so the table is descriptive. For DeepSeek, 9 of 127 judged Codeforces tasks and 3 of 22 judged jury tasks put mass on a failing program, 3.83 and 2.85 expected failing picks.

\begin{table}[h]
\centering
\small
\begin{tabular}{@{}lrr@{}}
\toprule
Chooser & Codeforces (132 sets) & Jury (23 sets) \\
\midrule
Public-test baseline & 66.69--67.23 & 54.20--56.37 \\
DeepSeek listwise & 95.98 & 83.82 \\
Sol listwise & 94.37 & 89.23 \\
Qwen3.8-Max listwise & 93.37 & 89.13 \\
GLM-5.2 listwise & 91.95 & 82.98--85.15 \\
Sol solve-and-agree & 84.07--84.61 & 73.00--75.18 \\
\midrule
DeepSeek, judged sets only (127 / 22) & 96.99 & 87.06 \\
Baseline on the same judged sets & 66.55--67.11 & 56.10--58.37 \\
\bottomrule
\end{tabular}
\caption{Probability (\%) of selecting an accepted program in mixed pass sets. Upper block: all mixed sets, fallback included (fallback tasks: DeepSeek 5/1, Sol 2/0, Qwen 17/1, GLM 22/6, solve-and-agree 6/0). Lower block: tasks where DeepSeek's judgment was used.}
\label{tab:app-mixedsets}
\end{table}

\textbf{Labels and exposure.} Of 23,200 candidate slots, 23,169 were delivered and 31 were not; nothing was regenerated. 13,274 delivered programs fail a public case, 1,334 fail an official hidden case, 8,480 pass the complete suite, and 81 (0.35\%) stay unresolved because of the environment. No task fault was confirmed and no task was excluded, so results with and without exclusions coincide. No comprehensive label-noise audit was run, so the label-noise rate of these pools is not established. Using conservative cutoffs for the pilot generators and DeepSeek, 1,372 evaluation tasks (all 1,133 Codeforces and 239 jury) predate every cutoff and 23 jury tasks postdate all of them; their gain is 0.58--2.75 [0.00, 7.68], below our 100-task floor for any conclusion. No cutoffs were set for Sol, Qwen3.8-Max or GLM-5.2.

\section{Judges, configuration and availability}
\label{app:judges}

\textbf{Configuration.} Table~\ref{tab:app-config} lists each judge on the prospective pools. Listwise judges make two reversed full-pool ballots on the 949 tasks with two or more passers or unknown status (1,057 $-$ 126 $+$ 18); the 375 tasks with no passer use the baseline without calls, except cached DeepSeek, which was also called there. Scores are restricted to public passers with uniform top ties, and an unavailable or invalid ballot sends the task to the baseline. Sampling fields are omitted. Sol uses the Responses interface with tools and storage disabled; the others use streamed chat completions. A request ceiling bounds transport attempts for one ballot. For Sol, further attempts were made only for slots that had produced no scientific answer, so eligibility never depended on labels or on answer content, and the first scientific answer was kept even when malformed. Returned identifiers do not attest to the served checkpoint or reasoning setting, and requested caps are not evidence of enforcement. On the retrospective collections, Sol judging uses requested medium reasoning (Appendix~\ref{app:effort} gives requested-low results), and the mixed-pool DeepSeek judgments are cached runs of the same model identifier.

\begin{table}[h]
\centering
\small
\begin{tabular}{@{}lllrr@{}}
\toprule
Judge & Model identifier & Requested effort & \makecell[r]{Output\\cap} & \makecell[r]{Requests\\per ballot} \\
\midrule
DeepSeek listwise & \texttt{deepseek-v4-pro} & low; thinking enabled & 32,768 & up to 2 \\
Qwen3.8-Max listwise & \texttt{qwen3.8-max} & provider default & 32,768 & up to 2 \\
GLM-5.2 listwise & \texttt{glm-5.2} & provider default & 65,536 & up to 2 \\
Sol listwise & \texttt{gpt-6.1-sol} & medium & 32,768 & up to 12 \\
Sol solve-and-agree & \texttt{gpt-6.1-sol} & medium & 32,768 & up to 12 \\
\bottomrule
\end{tabular}
\caption{Judge configuration on the prospective pools.}
\label{tab:app-config}
\end{table}

\textbf{Format check.} The original pilot check required at least 56 nonempty final answers out of 60 ballots and valid parses for all completed ones. Qwen3.8-Max passed it (60/60 strict). Sol (54 strict, 59 tolerant-valid) and GLM-5.2 (55 strict, 58 tolerant-valid) did not. At the authors' request after the pilot, the check became at least 57 of 60 scheduled ballots valid under the existing tolerant parser, with missing, empty and invalid ballots counted as failures. Sol and GLM-5.2 pass this check. The change preceded every additional-judge evaluation call and outcome join; DeepSeek's outcomes were already known. Prompts, settings, caps and parser code were unchanged, and every invalid evaluation ballot keeps the baseline fallback.

\textbf{Availability.} Table~\ref{tab:app-avail} separates parser validity from infrastructure failures. DeepSeek's 1,324 called tasks include the 375 tasks with no passer; on the 949 tasks every judge was called on, DeepSeek fell back on 16 (1.7\%). A task falls back when either ballot fails. Provider no-answers cause 18 of Sol's 21 fallback tasks, 50 of Qwen3.8-Max's 84 and 49 of GLM-5.2's 135; the rest have an invalid ballot.

\begin{table}[h]
\centering
\small
\begin{tabular}{@{}lrrrrr@{}}
\toprule
Judge & Valid / slots & Invalid & Infrastructure & Usable / called & Fallback \% \\
\midrule
DeepSeek & 2,616 / 2,648 & 32 & 0 & 1,293 / 1,324 & 2.3 \\
Qwen3.8-Max & 1,755 / 1,898 & 47 & 96 & 865 / 949 & 8.9 \\
GLM-5.2 & 1,707 / 1,898 & 99 & 92 & 814 / 949 & 14.2 \\
Sol listwise & 1,877 / 1,898 & 3 & 18 & 928 / 949 & 2.2 \\
Sol solve-and-agree & 1,062 / 1,075 & 12 & 1 & 981 / 1,075 & 8.7 \\
\bottomrule
\end{tabular}
\caption{Ballot validity and task availability on the prospective pools.}
\label{tab:app-avail}
\end{table}

\textbf{Usable-output diagnostic.} This post hoc check conditions each judge on its own usable called tasks and compares it with DeepSeek on the same task IDs (Table~\ref{tab:app-usable}). No difference from DeepSeek is distinguishable from zero, but GLM-5.2's identified order flips: it trails DeepSeek by 0.19--0.45 over the full frame (Table~\ref{tab:app-contrasts}) and leads it by 0.28--0.61 on its own usable tasks. Missingness may not be random, and the fallback-inclusive results in Table~\ref{tab:panel} remain primary.

\begin{table}[h]
\centering
\small
\setlength{\tabcolsep}{3pt}
\begin{tabular}{@{}lrlll@{}}
\toprule
Judge & Tasks & Judge gain [95\%] & DeepSeek gain [95\%] & Difference [95\%] \\
\midrule
Qwen3.8-Max & 865 & 4.76--5.87 [3.62, 7.10] & 4.48--5.18 [3.45, 6.31] & $-$0.03 to 0.99 [$-$0.70, 1.71] \\
GLM-5.2 & 814 & 4.91--5.57 [3.81, 6.75] & 4.48--5.12 [3.40, 6.29] & 0.28--0.61 [$-$0.24, 1.15] \\
Sol listwise & 928 & 4.67--5.54 [3.60, 6.72] & 4.74--5.37 [3.71, 6.51] & $-$0.32 to 0.43 [$-$1.00, 1.17] \\
Solve-and-agree & 981 & 2.78 [2.11, 3.48] & 4.34--4.58 [3.43, 5.56] & $-$1.81 to $-$1.56 [$-$2.60, $-$0.85] \\
\bottomrule
\end{tabular}
\caption{Gains (pp) on each judge's usable called tasks, 10,000 draws.}
\label{tab:app-usable}
\end{table}

\textbf{Paired contrasts.} Table~\ref{tab:app-contrasts} pairs the judges on the same tasks. All listwise-versus-listwise intervals include zero on the combined frames; the only exception in any source cohort is DeepSeek minus GLM-5.2 on Codeforces public-pass tasks, 0.61 [0.11, 1.16]. Every listwise judge has a higher gain than solve-and-agree on both combined frames, with intervals above zero; on jury cohorts alone those intervals include zero.

\begin{table}[h]
\centering
\small
\begin{tabular}{@{}lll@{}}
\toprule
Contrast & Full frame [95\%] & Public pass [95\%] \\
\midrule
DeepSeek $-$ Sol listwise & $-$0.25 to 0.25 [$-$0.73, 0.70] & $-$0.03 to 0.24 [$-$0.59, 0.82] \\
DeepSeek $-$ Qwen3.8-Max & $-$0.21 to 0.40 [$-$0.71, 0.88] & 0.03--0.45 [$-$0.55, 1.07] \\
DeepSeek $-$ GLM-5.2 & 0.19--0.45 [$-$0.21, 0.87] & 0.43--0.52 [$-$0.08, 1.07] \\
Sol listwise $-$ Qwen3.8-Max & $-$0.21 to 0.40 [$-$0.62, 0.82] & $-$0.05 to 0.32 [$-$0.51, 0.81] \\
Sol listwise $-$ GLM-5.2 & 0.05--0.60 [$-$0.45, 1.14] & 0.19--0.55 [$-$0.46, 1.20] \\
Qwen3.8-Max $-$ GLM-5.2 & $-$0.10 to 0.56 [$-$0.59, 1.08] & $-$0.02 to 0.49 [$-$0.65, 1.12] \\
DeepSeek $-$ solve-and-agree & 1.17--1.59 [0.64, 2.21] & 1.56--1.87 [0.88, 2.65] \\
Sol listwise $-$ solve-and-agree & 1.11--1.66 [0.52, 2.33] & 1.43--1.79 [0.70, 2.60] \\
Qwen3.8-Max $-$ solve-and-agree & 0.96--1.62 [0.34, 2.30] & 1.22--1.73 [0.46, 2.55] \\
GLM-5.2 $-$ solve-and-agree & 0.88--1.25 [0.33, 1.84] & 1.09--1.39 [0.42, 2.15] \\
\bottomrule
\end{tabular}
\caption{Paired differences between judges on the prospective pools (pp, 10,000 draws).}
\label{tab:app-contrasts}
\end{table}

\textbf{Solve-and-agree inputs.} Sol writes one solution and up to eight test inputs without seeing the candidates. The solution must pass the public examples; candidates are then ranked by output agreement with it. Of 1,075 called tasks, 981 give a usable ranking and 94 fall back: 42 solutions fail the public examples, 32 agreement measurements are unresolved, 7 break the output contract and 13 return no strict solution (12 invalid, 1 infrastructure). Released validators exist for 104 of 317 jury tasks. Supported validators adjudicate 274 of 1,128 proposed jury inputs and reject 4 (1.46\%); 854 jury inputs and all 5,450 Codeforces inputs remain unverified. Primary scoring uses every proposed input. Keeping only validator-accepted inputs leaves a filtered ranking on 37 of 187 called jury tasks and drops the jury gain from 1.36 [0.54, 2.38] to 0.06 [0.00, 0.19] (public-pass jury: 2.35 [0.94, 4.12] to 0.11 [0.00, 0.33]). That drop reflects lost coverage, not evidence that rejected inputs drive the gain.

\section{Missing judgments, public failures, exclusions and limits}
\label{app:limits}

\textbf{Public-failing picks.} Table~\ref{tab:app-pubfail} gives, for tasks with a known public passer and a completed full-pool pick, how often the judge's top full-pool pick fails a public example. Skipped singletons are unobserved, not failed.

\begin{table}[h]
\centering
\small
\begin{tabular}{@{}llrrrr@{}}
\toprule
Collection & Chooser & Public-fail \% & Picks & Missing & Singleton \\
\midrule
Functions/16 & Sol pointwise & 2.07 & 242 & 12 & 0 \\
 & Sol listwise & 3.08 & 220 & 34 & 0 \\
 & Athene-RM-70B & 22.83 & 254 & 0 & 0 \\
Functions/32 & Sol pointwise & 2.02 & 237 & 15 & 0 \\
 & Sol listwise & 1.82 & 242 & 10 & 0 \\
 & Athene-RM-70B & 20.63 & 252 & 0 & 0 \\
Sol-LCB/16 & Sol pointwise & 0.89 & 135 & 7 & 0 \\
 & Sol listwise & 0.79 & 131 & 11 & 0 \\
Mixed/16 & Sol pointwise & 9.77 & 355 & 5 & 0 \\
 & Sol listwise, strict & 10.31 & 264 & 96 & 0 \\
 & Sol listwise, tolerant & 8.66 & 359 & 1 & 0 \\
 & DeepSeek listwise & 7.21 & 344 & 16 & 0 \\
Prospective/16 & DeepSeek listwise & 9.68 & 917 & 14 & 126 \\
\bottomrule
\end{tabular}
\caption{Share of completed full-pool top picks that fail a public example.}
\label{tab:app-pubfail}
\end{table}

\textbf{Unfiltered judging.} Against the always-picking public control over all audited tasks, with judges allowed to pick any candidate, Athene loses 17.45 [$-$23.15, $-$11.67] on Python functions at 16 candidates. At requested-low Sol reasoning, Sol pointwise and listwise lose 2.57 [$-$5.96, 0.79] and 2.60 at 16 candidates, and 4.54 [$-$8.43, $-$0.91] and 10.31 [$-$14.20, $-$6.12] at 32; on Sol-generated LiveCodeBench, listwise loses 3.51--4.48 [$-$8.18, $-$0.48] and pointwise 2.98--4.46. On the mixed pools, unfiltered judging over all 485 tasks still gains 5.47--6.08 [3.28, 8.33] (Sol pointwise, requested low) and 6.18--6.91 [3.78, 9.29] (DeepSeek). Reranking only public passers, with the public-test choice as fallback, gains 8.12--8.64 (Sol pointwise) and 8.54--8.99 (DeepSeek) over the same 485 tasks, 142.0--148.6\% and 130.2--138.3\% of the unfiltered gains.

\textbf{Exclusions and label noise.} Logged task faults exclude 14 of 412 standard code tasks (3.40\%): 8 LiveCodeBench checker faults declared before analysis and 6 Python-function contract or checker faults found in a later uniform audit. A targeted audit found at least 69 of 10,784 candidate labels wrong (0.64\%, a lower bound). On the mixed pools, 13 of 500 scheduled tasks were not source-eligible and 2 of 487 have contradictory labels (0.41\%); 1 of 164 question-answering tasks is excluded for a contradictory label. Table~\ref{tab:app-raw} shows results with and without the exclusions. For the two excluded mixed tasks, which have no cached ranks, letting each task's gain lie anywhere in $[-1, 1]$ gives a 487-task Sol pointwise range of 9.09--10.65\pp{}.

\begin{table}[h]
\centering
\small
\begin{tabular}{@{}lll@{}}
\toprule
Collection (Sol pointwise, 16, full frame) & With exclusions: tasks / gain & All tasks: tasks / gain \\
\midrule
Python functions & 256 / 4.07 & 262 / 4.31 \\
Sol-generated LiveCodeBench & 142 / 0.02--1.25 & 150 / 0.02--1.18 \\
Mixed Codeforces/LiveCodeBench & 485 / 9.54--10.28 & 485 / 9.54--10.28 \\
\bottomrule
\end{tabular}
\caption{Gains (pp) with and without logged task-fault exclusions.}
\label{tab:app-raw}
\end{table}

\textbf{Execution limits.} Codeforces programs run the unchanged main script on real standard input with a fixed per-case wall deadline of three times the official limit, observed memory guards and the supplied comparator. The 3$\times$ rule was calibrated on 128 locally accepted references (7,684 cases) before relabelling. On the mixed pools it resolved most unknown labels: 493 unknowns fell to 31, mostly by turning deadline cases into failures. LiveCodeBench keeps its compatibility semantics and six-second alarm. Timing replays use fresh invocations per public case, so small inputs mainly reflect start-up. Under a generous view that keeps 353 unknowns, the mixed-pool full-frame gain of always judging is 1.97--16.09 [$-$0.61, 18.90] for Sol pointwise and 0.25--11.94 [$-$2.56, 14.78] for DeepSeek; both intervals include zero.

\section{Requested reasoning setting}
\label{app:effort}

Sol procedures on the retrospective collections were run at requested low and requested medium reasoning, with the same pools, controls, labels, caps, parsers and fallback rules (Table~\ref{tab:app-effort}). The paper reports the medium results as primary whatever their direction. The two runs happened at different times, and served settings cannot be verified, so this table describes sensitivity, not a causal effect of reasoning effort. Medium point estimates are higher on the mixed pools, and the low and medium intervals overlap in every row. At low, Sol listwise is the only Sol-generated LiveCodeBench chooser whose interval excludes zero, with under one expected win. At low, Sol pointwise exceeds the generator prior by 2.09--2.51 [0.36, 4.22] instead of 3.69--4.10, and Sol output agreement gains 0.78--0.90 [$-$0.10, 1.78].

\begin{table}[h]
\centering
\small
\begin{tabular}{@{}llll@{}}
\toprule
Collection & Sol chooser & Requested low [95\%] & Requested medium [95\%] \\
\midrule
Functions/16 & pointwise & 3.58 [1.51, 5.70] & 3.78 [1.80, 5.77] \\
 & listwise & 3.63 [1.60, 5.71] & 3.13 [1.04, 5.26] \\
 & own tests & 4.01 [1.93, 6.12] & 4.26 [2.22, 6.39] \\
Functions/32 & pointwise & 3.17 [0.90, 5.43] & 3.24 [0.98, 5.41] \\
 & listwise & 2.64 [0.50, 4.80] & 3.66 [1.42, 5.93] \\
 & own tests & 2.97 [0.83, 5.11] & 2.78 [0.49, 5.07] \\
Sol-LCB/16 & pointwise & $-$0.26 to 1.22 [$-$1.75, 2.66] & 0.02--1.25 [$-$0.82, 2.79] \\
 & listwise & 0.36--0.63 [0.04, 1.24] & 0.28--0.81 [$-$0.20, 1.49] \\
 & own tests & 0.28--0.86 [$-$0.20, 1.54] & 0.22--0.68 [$-$0.37, 1.34] \\
Mixed/16 & pointwise & 9.33--9.90 [7.06, 12.28] & 10.89--11.52 [8.62, 13.96] \\
 & listwise, strict & 4.62--5.00 [2.99, 6.79] & 6.75--7.29 [4.85, 9.40] \\
 & solve-and-agree & 2.51--2.59 [1.53, 3.77] & 3.48--3.57 [2.29, 4.96] \\
\bottomrule
\end{tabular}
\caption{Sol gains (pp, public-pass tasks, with fallback, 20,000 draws) at the two requested settings.}
\label{tab:app-effort}
\end{table}

\section{Question answering}
\label{app:qa}

Question answering has no executable public pass set, so the comparison is different. On 163 audited GPQA, MATH and MMLU-Pro tasks, the control solves each question once without seeing the candidates, then chooses uniformly among candidate answers that match its solution, or among all candidates when none match. Its yield measures the selected candidate, not the solver's own accuracy. Unavailable QA judgments receive zero yield rather than a fallback, so the contrast includes availability. Pointwise intervals include zero, and listwise judging is worse than the control at both pool sizes (Table~\ref{tab:app-qa}).

\begin{table}[h]
\centering
\small
\begin{tabular}{@{}rrlrr@{}}
\toprule
Candidates & Control yield \% & Sol judge & Gain over control & 95\% interval \\
\midrule
16 & 85.54 & pointwise & 1.96 & [$-$2.87, 6.93] \\
16 & 85.54 & listwise & $-$12.38 & [$-$19.03, $-$5.94] \\
32 & 87.25 & pointwise & $-$1.31 & [$-$7.23, 4.65] \\
32 & 87.25 & listwise & $-$16.84 & [$-$24.55, $-$9.27] \\
\bottomrule
\end{tabular}
\caption{Question answering at requested medium reasoning (pp, 163 tasks).}
\label{tab:app-qa}
\end{table}

\section{Cost of judging}
\label{app:cost}

Table~\ref{tab:app-cost} gives the cost per extra accepted selection on the prospective pools, where extra selections are the full-frame gain times 1,450. Liability adds metered tariff estimates to holds for calls whose usage was not reported; holds are reservations, not spend, and dominate Sol's figure. DeepSeek's total includes \$32.14 metered on the 375 tasks with no passer, which cannot change any outcome. The ranges reflect unresolved labels and are not confidence intervals.

\begin{table}[H]
\centering
\small
\begin{tabular}{@{}lrrrr@{}}
\toprule
Judge & Extra accepted & Liability (\$) & \$ per extra, liability & \$ per extra, metered \\
\midrule
DeepSeek & 44.30--50.39 & 90.23 & 1.79--2.04 & 1.35--1.54 \\
Qwen3.8-Max & 41.2--50.8 & 181.76 & 3.58--4.42 & 2.23--2.76 \\
GLM-5.2 & 40.0--45.4 & 133.12 & 2.93--3.33 & 2.43--2.75 \\
Sol listwise & 43.3--51.4 & 4,265.01 & 83.0--98.4 & 1.30--1.54 \\
Sol solve-and-agree & 27.3 & 729.59 & 26.76 & 0.60 \\
\bottomrule
\end{tabular}
\caption{Judging cost per extra accepted selection on the prospective pools.}
\label{tab:app-cost}
\end{table}

\end{document}